\documentclass[letterpaper, 10 pt, conference]{ieeeconf}
\IEEEoverridecommandlockouts
\usepackage[T1]{fontenc}
\usepackage{amsmath,amssymb}
\usepackage{bm}
\usepackage{graphicx}
\usepackage{booktabs}
\usepackage{cite}
\newcommand{\rank}{\operatorname{rank}}
\newtheorem{theorem}{Theorem}

\newtheorem{proposition}{Proposition}
\usepackage[dvipsnames]{xcolor}
\usepackage{tikz}
\title{Toward Disturbance Intelligence: Understanding, Reconstruction, and Utilization of Disturbances in Fixed-Wing Aircraft}

\author{Qin Lin%
\thanks{Qin Lin is with the Department of Engineering Technology and the Department of Electrical and Computer Engineering, University of Houston, Houston, TX, USA.}%
}
\begin{document}

\maketitle

\begin{abstract}
A central question in control theory is how to reject
disturbances. Because the same disturbance can hinder one
task and help another, a broader question is which effects
a controller should suppress and which it should exploit.
This paper develops a framework for disturbance intelligence
that integrates disturbance understanding, reconstruction
and utilization for a class of discrete-time nonlinear
multivariable systems. The observer estimates the difference between the equivalent disturbance acting on the system and the input that would produce the desired motion without control. The controller compensates only for this difference, allowing beneficial disturbance effects to contribute to reference tracking. The framework shows how to
select sensors and represent disturbances so that this
difference can be reconstructed even when disturbances and
control inputs act through different channels. In fixed-wing
aircraft simulations, the controller took advantage of favorable
winds to reduce actuator demand while maintaining tracking
accuracy.
\end{abstract}

\begin{keywords}
disturbance intelligence, disturbance reconstruction, sensor
selection, extended state observer, fixed-wing aircraft
\end{keywords}

\section{Introduction}

Disturbance rejection is one of the central problems in control
theory. Many control designs treat disturbances as nuisances
whose effects should be suppressed as far as possible. Yet the
same external force that disrupts one task may help accomplish
another. In a lower-limb exoskeleton, opposing every torque
exerted by the wearer could hinder volitional motion~\cite{yu2022task}. In flight
control, an updraft that disrupts altitude regulation can help a
glider gain altitude and conserve energy~\cite{allen2007soaring}.

How can a controller determine which disturbance effects to
suppress and which to exploit? The term \emph{disturbance
intelligence} (DI) refers to the ability to make this distinction
and act on it. This paper focuses on three aspects of DI.
\emph{(i) Disturbance understanding} identifies how a disturbance
helps or hinders the task.
\emph{(ii) Disturbance reconstruction} determines which
task-relevant effects can be inferred from the measurements
and estimates them.
\emph{(iii) Disturbance utilization} uses these estimates to
suppress adverse effects while retaining favorable ones.

Recent work has challenged the premise that complete disturbance
rejection is always desirable. Xie et al.~\cite{xie2025refined}
proposed adapting the response to disturbances according to
the task and the available system resources. Hu et
al.~\cite{hu2025disturbance} showed that complete rejection
can be suboptimal and incorporated disturbance estimates
into an approximate optimal control law. For reference tracking, Qin et
al.~\cite{qin2021enhanced} defined the negative disturbance as the
difference between the actual disturbance and the input
needed to sustain the desired motion. They use a generalized
extended state observer (GESO) \cite{li2011generalized} to estimate this difference
and compensate only for it.

Despite these advances, existing selective disturbance compensation approaches remain limited in three respects. i) System structure: The framework in~\cite{qin2021enhanced} is developed for single-input single-output (SISO) systems. ii) Disturbance representation: Multiple disturbances are combined into a single matched equivalent input disturbance~\cite{qin2021enhanced}. iii) Disturbance characteristics: The convergence guarantees in~\cite[Assumption~2]{li2011generalized} and~\cite[Assumptions~3 and~7]{qin2021enhanced} require disturbances to converge to constant values, an assumption that is often unrealistic in practice.

Our preliminary work on multi-input multi-output (MIMO)
model-based extended state observers (MB-ESOs)~\cite{chen2026mbeso}
investigated \emph{disturbance reconstructability} for given
disturbance channels and measurements. Building on this
foundation, the proposed framework for DI offers two advances.
The first is \emph{generalization}. The framework extends
selective disturbance compensation to a class of discrete-time
nonlinear MIMO systems with matched and mismatched equivalent
disturbances, without requiring disturbance convergence.
The second is \emph{integrated design}. Reconstructability
guides the choice of disturbance representation, sensor
configuration, observer and compensation law. A fixed-wing
aircraft case study illustrates the design.

The three contributions correspond to the three aspects of DI,
namely understanding, reconstruction and utilization.


\begin{enumerate}
\item \textbf{Equivalent Disturbance Representation.}
We extend the equivalent input disturbance approach
in~\cite{qin2021enhanced} from SISO to MIMO systems
and allow both matched and mismatched equivalent
disturbance channels while preserving both measured
and controlled outputs.

\item \textbf{Reconstructability-Aware Sensing.}
We establish a necessary and sufficient criterion
for selecting sensor configurations that ensure
both disturbance reconstructability and task
equivalence for a prescribed full vector relative degree.

\item \textbf{Dynamic Selective Compensation.}
The controller uses dynamic disturbance decoupling~\cite{marro2005feedforward}
to compensate only for the reconstructed harmful disturbance
while retaining the contribution of beneficial disturbances
to reference tracking.
\end{enumerate}

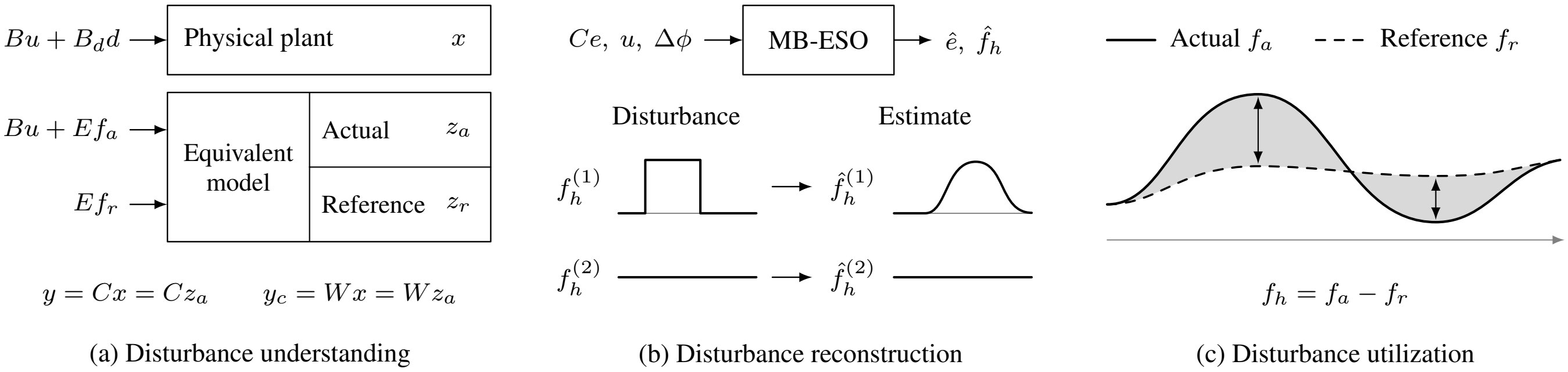
\begin{figure*}[htbp]
\centering
\resizebox{\textwidth}{!}{
\begingroup%
\begin{tikzpicture}[
 x=1mm,y=1mm,>=latex,line cap=round,line join=round,
 font=\rmfamily\fontsize{8.5}{10}\selectfont,
 every node/.style={inner sep=0pt},
 captiontext/.style={font=\rmfamily\fontsize{8.2}{9.5}\selectfont},
 wire/.style={line width=.45pt},
 guide/.style={line width=.35pt,draw=black!50},
 signal/.style={line width=.75pt}]
\node at (28.5,0) {(a) Disturbance understanding};
\node at (90.5,0) {(b) Disturbance reconstruction};
\node at (150.7,0) {(c) Disturbance utilization};
\draw[wire] (19.2,31.6) rectangle (55.6,39.4);
\node[anchor=west] at (21,35.5) {Physical plant};
\node at (52,35.5) {$x$};
\draw[wire] (19.2,12.8) rectangle (55.6,29.6);
\draw[line width=.4pt] (35.2,12.8)--(35.2,29.6) (35.2,21.2)--(55.6,21.2);
\node[captiontext,align=center] at (27.2,21.2) {Equivalent\\model};
\foreach \yy/\lbl/\state in {25.4/Actual/z_a,17/Reference/z_r}{
 \node[captiontext,anchor=west] at (36.5,\yy) {\lbl};
 \node at (52,\yy) {$\state$};
}
\foreach \yy/\term in {35.5/{Bu+B_d d},25.4/{Bu+Ef_a},17/{Ef_r}}{
 \node[anchor=east] at (13.9,\yy) {$\term$};
 \draw[wire,->] (15,\yy)--(19.2,\yy);
}
\node at (28.5,6.9) {$y=Cx=Cz_a \qquad y_c=Wx=Wz_a$};
\node[anchor=east] at (78.3,35.5) {$Ce,\ u,\ \Delta\phi$};
\draw[wire,->] (79.7,35.5)--(84,35.5);
\draw[wire] (84,31.6) rectangle (101,39.4);
\node at (92.5,35.5) {MB-ESO};
\draw[wire,->] (101,35.5)--(105.3,35.5);
\node[anchor=west] at (106.7,35.5) {$\hat e,\ \hat f_h$};
\node at (76.5,27) {Disturbance};
\node at (104.5,27) {Estimate};
\foreach \yy/\idx in {19/1,8.8/2}{
 \node at (65.6,\yy) {$f_h^{(\idx)}$};
 \node at (96.4,\yy) {$\hat f_h^{(\idx)}$};
 \draw[wire,->] (87.3,\yy)--(91.8,\yy);
}
\draw[guide] (70,16)--(85.5,16) (101,16)--(116.5,16);
\draw[signal] (70,16)--(73,16)--(73,22)--(79.2,22)--(79.2,16)--(85.5,16);
\draw[signal] (101,16)--(104.5,16) .. controls (107,16) and (106.8,21.8) .. (110.2,21.8)
 .. controls (113.6,21.8) and (112.8,16.1) .. (116.5,16.05);
\draw[signal] (70,8.8)--(85.5,8.8) (101,8.8)--(116.5,8.8);
\draw[line width=.8pt] (125,35.5)--(130.4,35.5);
\node[anchor=west] at (132,35.5) {Actual $f_a$};
\draw[line width=.65pt,dashed] (148.5,35.5)--(154.1,35.5);
\node[anchor=west] at (155.7,35.5) {Reference $f_r$};
\begin{scope}[shift={(1mm,4mm)}]
\draw[guide,->] (124,9)--(175.5,9);
\def\actpath{(124,13) .. controls (131,13) and (132,25.4) .. (141,25.4)
 .. controls (149,25.4) and (151,11) .. (161,11)
 .. controls (167,11) and (169,17) .. (175,18)}
\def\refpath{(124,13) .. controls (130,13) and (132,17.3) .. (141,17.3)
 .. controls (148,17.3) and (153,16.2) .. (161,16.2)
 .. controls (168,16.2) and (169,17) .. (175,18)}
\fill[black!15] \actpath
 .. controls (169,17) and (168,16.2) .. (161,16.2)
 .. controls (153,16.2) and (148,17.3) .. (141,17.3)
 .. controls (132,17.3) and (130,13) .. (124,13)--cycle;
\draw[line width=.8pt] \actpath;
\draw[dashed,line width=.65pt] \refpath;
\draw[<->,line width=.4pt] (141,17.55)--(141,25.15);
\draw[<->,line width=.4pt] (161,11.25)--(161,15.95);

\end{scope}
\node at (150.7,6.9) {$f_h=f_a-f_r$};
\end{tikzpicture}%
\endgroup}
\caption{Disturbance intelligence for reference tracking.
(a) For the same control input and consistent initial conditions,
$x$ and $z_a$ yield identical measured and controlled outputs.
The reference uses $u=0$.
(b) With identical effective channel responses, each estimate responds
only to its corresponding disturbance component.
(c) The controller compensates for the difference between $f_a$ and $f_r$
(shaded).}
\label{fig:di}
\end{figure*}

\section{Problem Formulation}

Let $D_h x_k=(x_{k+1}-x_k)/h$ for sampling period $h>0$.
The physical plant in Fig.~\ref{fig:di}(a) is a discrete-time
nonlinear system
\begin{equation}
\begin{aligned}
 D_h x_k &= A x_k+B u_k+\phi(y_k)+B_d d_k,\\
 y_k &= C x_k,\qquad y_{c,k}=W x_k .
\end{aligned}
\label{eq:physical}
\end{equation}
Here, $x_k\in\mathbb R^n$ is the physical state,
$u_k\in\mathbb R^{n_u}$ is the control input,
and $d_k\in\mathbb R^m$ is the unknown physical disturbance.
The measured outputs $y_k\in\mathbb R^p$ and the controlled
outputs $y_{c,k}\in\mathbb R^{n_c}$ need not coincide.
The nonlinear term $\phi(y_k)$ is a known function of
the measured outputs.

We seek a model (middle row of Fig.~\ref{fig:di}(a)) that is
input-output equivalent to the physical plant,
\begin{equation}
 D_h z_{a,k}=A z_{a,k}+B u_k+\phi(Cz_{a,k})+E f_{a,k},
 \label{eq:equiv}
\end{equation}
where $f_{a,k}\in\mathbb R^p$ represents the effects of $d_k$ and
$E\in\mathbb R^{n\times p}$ has full column rank. To preserve both the sensor
readings and the tracking error under the same control
input and consistent initial conditions, we require
\begin{equation}
 Cz_{a,k}=Cx_k,\qquad Wz_{a,k}=Wx_k .
 \label{eq:equivalence}
\end{equation}
These equalities allow $z_{a,k}$ to differ from $x_k$. This
gives us freedom to choose where the equivalent disturbances
enter so that they can be reconstructed from the measurements.

With $p$ measurements, at most $p$ arbitrary independent
inputs can be reconstructed~\cite{ansari2019deadbeat}. The square
MB-ESO design~\cite{chen2026mbeso} uses $p$ equivalent channels
even when $m\ne p$.

What beneficial disturbance would produce reference trajectory $r_k$ without help from
the controller? To find this input $f_{r,k}$, we set $u_k=0$
only in the reference model at the bottom of
Fig.~\ref{fig:di}(a)~\cite{qin2021enhanced},
\begin{equation}
\begin{aligned}
 D_h z_{r,k}&=A z_{r,k}+\phi(Cz_{r,k})+E f_{r,k},\\
 Wz_{r,k}&=r_k .
\end{aligned}
 \label{eq:ref}
\end{equation}
The beneficial disturbance $f_r$ and the total disturbance in the equivalent system $f_a$ can be compared channel by
channel. Define the state tracking error and harmful disturbance as
\begin{equation}
 e_k=z_{a,k}-z_{r,k},\qquad f_{h,k}=f_{a,k}-f_{r,k}.
 \label{eq:target}
\end{equation}
Compensating only for the shaded gap in Fig.~\ref{fig:di}(c)
retains the part of $f_a$ that helps produce the desired motion.
Subtracting \eqref{eq:ref} from \eqref{eq:equiv} and using
\eqref{eq:equivalence} gives
\begin{equation}
 D_h e_k=Ae_k+Bu_k+\Delta\phi_k+Ef_{h,k},
 \label{eq:error}
\end{equation}
where $\Delta\phi_k=\phi(y_k)-\phi(Cz_{r,k})$ is known
from the measurements and the reference generator.
The measured and controlled outputs of the error system
satisfy
\begin{equation}
 Ce_k=y_k-Cz_{r,k},\qquad We_k=y_{c,k}-r_k .
 \label{eq:erroroutputs}
\end{equation}
The observer in Fig.~\ref{fig:di}(b) uses $Ce_k$, $u_k$ and
$\Delta\phi_k$ to estimate $e_k$ and $f_{h,k}$. Without decoupling,
a strong disturbance in one channel can mask a weak one
in another. In the figure, a pulse in the first channel leaves
the second estimate unchanged.

For each candidate sensor configuration $C$, Theorem~\ref{thm:sensor} determines
when a choice of $E$ guarantees both output equivalence in \eqref{eq:equivalence} and
reconstructability of $f_h$.

\section{Main Results}
\subsection{Task-Oriented Disturbance Representation}
\label{sec:representation}


We first consider a state shift linear in the current disturbance,
\begin{equation}
 z_{a,k}=x_k-Xd_k.
 \label{eq:shift}
\end{equation}
The shift $Xd_k$ must leave both outputs unchanged for every
$d_k$, so $CX=0$ and $WX=0$.

Since $D_h z_{a,k}=D_h x_k-X(D_h d_k)$, substituting
\eqref{eq:physical} and using $Cx_k=Cz_{a,k}$ yields
\begin{equation}
\begin{aligned}
 D_hz_{a,k}={}&Az_{a,k}+Bu_k+\phi(Cz_{a,k})\\
              &+(B_d+AX)d_k-X(D_hd_k) .
\end{aligned}
 \label{eq:shifted}
\end{equation}
To represent both disturbance terms in \eqref{eq:shifted}
through $E$ in \eqref{eq:equiv}, we seek an equivalent
disturbance of the form
\begin{equation}
 f_{a,k}=(\mathcal H d)_k
 =U_0d_k+U_1(D_hd_k),
 \label{eq:equivdist}
\end{equation}
where $X$, $U_0$, and $U_1$ are constant matrices
to be determined.
Equation~\eqref{eq:equivdist} relates $f_a$ to $d$.
The observer estimates $f_h$ directly from $Ce_k$, $u_k$,
and $\Delta\phi_k$ without measuring $d_k$, computing its
forward difference, or knowing $d_{k+1}$ in advance.

\begin{proposition}[Input-output equivalence]
\label{prop:equivalence}
Suppose the two models share the same control input,
$z_{a,0}=x_0-Xd_0$, and $f_a$ is given by \eqref{eq:equivdist}.
Then \eqref{eq:shift} and \eqref{eq:equivalence} hold for
all disturbance and control sequences if and only if
\begin{equation}
 CX=0,\; WX=0,\; EU_0=B_d+AX,\; EU_1=-X .
 \label{eq:match}
\end{equation}
\end{proposition}

\begin{proof}
Substituting \eqref{eq:shift} into \eqref{eq:equivalence}
for all $d_k$ gives $CX=0$ and $WX=0$. Substituting
\eqref{eq:equivdist} into \eqref{eq:equiv} and subtracting
\eqref{eq:shifted} gives
\[
 (EU_0-B_d-AX)d_k+(EU_1+X)(D_hd_k)=0 .
\]
For any $d_k$ and any vector $v$, choosing $d_{k+1}=d_k+hv$
gives $D_hd_k=v$.
Both coefficients must therefore vanish, giving the last
two conditions in \eqref{eq:match}. Conversely,
\eqref{eq:match} preserves \eqref{eq:shift} at each step
and hence both output equalities.
\end{proof}

The result extends to deterministic causal output feedback.
With identical controller initialization and commands, equal
measurement histories yield equal control inputs at each step.

Proposition~\ref{prop:equivalence} shows how to represent the
effects of $d$ on the measured and controlled outputs using
$f_a$. These channels can also represent what a desired motion
requires, even when no physical disturbance can supply it. For example, consider a scalar physical disturbance $d$ with
the equivalent representation
\begin{equation}
 f_{a,k}=\begin{bmatrix}a d_k-cD_hd_k\\ b d_k\end{bmatrix},
 \qquad b\ne0 .
 \label{eq:compat}
\end{equation}
A physical disturbance may not be able to produce the
desired motion, even when an equivalent disturbance can.
To see this, suppose the reference motion requires
$f_{r,k}=[\rho_k,0]^T$ with $\rho\not\equiv0$.
If such a physical disturbance $d_r$ existed,
\eqref{eq:compat} would require
$ad_{r,k}-cD_hd_{r,k}=\rho_k,\quad bd_{r,k}=0$.
Since $b\ne0$, the second equation implies
$d_{r,k}=0$ for all $k$, contradicting the first equation. Thus, defining the harmful disturbance as $d-d_r$
is not always possible. The equivalent disturbance
representation allows us to define it as $f_h=f_a-f_r$ even when $d_r$ does not exist.


\subsection{Reconstructability-Aware Sensing and Estimation}

Section~\ref{sec:representation} establishes input-output
equivalence for the shift \eqref{eq:shift}. To reconstruct
$f_h$ with the MB-ESO~\cite{chen2026mbeso}, we require a
full vector relative degree from the equivalent
disturbance inputs to the measured outputs.

Given a candidate sensor configuration $C$, can we
choose $E$ to satisfy both requirements?
Theorem~\ref{thm:sensor} answers this question without
specifying $E$ in advance.

\textbf{MB-ESO requirement.}
Let $c_i$ be row $i$ of $C$ and prescribe relative degrees
$\nu_i\ge 1$ with $\sum_i\nu_i=n$.
Row $i$ of $F$ is $c_iA^{\nu_i-1}$. Stack all rows
$c_iA^j$ with $0\le j<\nu_i-1$ in $R_-$.
The full vector relative degree condition is
\begin{equation}
 R_-E=0,\qquad \rank(FE)=p .
 \label{eq:rd}
\end{equation}
For example, $(2,2)$ gives $R_-=C$ and $F=CA$, so
\eqref{eq:rd} requires $CE=0$ and $\rank(CAE)=2$.

\textbf{Input-output equivalence.}
Let $s_k=x_k-z_{a,k}$. Equal measurements require $Cs_k=0$,
so the nonlinear terms cancel when subtracting
\eqref{eq:equiv} from \eqref{eq:physical}. This gives
\begin{equation}
 Ef_{a,k}=B_dd_k+As_k-D_hs_k .
 \label{eq:forcegen}
\end{equation}
Since $R_-E=0$, multiplying \eqref{eq:forcegen} by $R_-$
eliminates $Ef_{a,k}$. Starting from $c_i s_k=0$, this
gives $c_iAs_k=-c_iB_dd_k$ for $\nu_i\ge2$.
Repeating for $1\le j<\nu_i$ gives
\begin{equation}
 c_iA^js_k=-\sum_{\ell=0}^{j-1}
 c_iA^{j-1-\ell}B_d(D_h^\ell d_k).
 \label{eq:rowrec}
\end{equation}
Stack $R_-$ above $F$ to form $\mathcal O$. If $\mathcal O$
is invertible, $Cs_k=0$ and \eqref{eq:rowrec} uniquely
determine $s_k$. Since $\ell\le j-1\le\nu_i-2$, the shift
can involve differences of $d_k$ up to order $\nu_*-2$,
where $\nu_*=\max_i\nu_i$. Thus
\begin{equation}
 s_k=\sum_{\ell=0}^{\nu_*-2}X_\ell(D_h^\ell d_k),
 \qquad D_h^0d_k=d_k .
 \label{eq:shiftgen}
\end{equation}
An empty sum gives $s_k=0$. The two tests below check
whether $E$ can satisfy \eqref{eq:rd} and whether $Ws_k=0$
for every disturbance sequence, respectively.

\begin{theorem}
\label{thm:sensor}
\textit{Existence of $E$ for fixed $C$.}
For the prescribed degrees, an $E$ satisfying both
\eqref{eq:equivalence} and \eqref{eq:rd} for all physical trajectories
under common controls and consistent initialization exists if and only if
\begin{equation}
 \boxed{
 \underbrace{\vphantom{(\nu_*)}\rank\mathcal O=n}_{\text{\footnotesize Reconstructability}}
 \qquad
 \underbrace{WX_\ell=0\quad(0\le\ell\le\nu_*-2)}_{\text{\footnotesize Task equivalence}}
 }
 \label{eq:test}
\end{equation}
Then any basis of $\ker R_-$ gives the columns of $E$.
\end{theorem}
\begin{proof}
If a linear combination of the rows of $\mathcal O$ is
zero, multiplying by $E$ forces the coefficients of $F$
to vanish by \eqref{eq:rd}. Multiplying successively by
$AE,A^2E,\ldots$ eliminates each preceding row. Hence
$\mathcal O$ is invertible and \eqref{eq:rowrec} fixes the shift.
At any step, successive samples of $d$ determine its differences
by an invertible triangular map. Thus $Ws_k=0$ for all $d$
requires $WX_\ell=0$ for every $\ell$.

Conversely, invertibility gives $\dim\ker R_-=p$ and makes
$F$ injective on this kernel, so any basis $E$ satisfies
\eqref{eq:rd}. Construct $s_k$ from $Cs_k=0$ and
\eqref{eq:rowrec}. Then $Ws_k=0$ by the second test.
The recursion makes the right side of \eqref{eq:forcegen}
lie in $\ker R_-=\operatorname{im}E$, yielding the required
$f_{a,k}$ and $z_{a,k}=x_k-s_k$.
\end{proof}

\textbf{Reconstruction of} $\boldsymbol{f_h}$.
Let $A_0=I+hA$ and $E_0=hE$. There are no finite invariant
zeros since $Cx=0$ and $(\lambda I-A_0)x=E_0f$ imply
$\mathcal O x=0$ by \eqref{eq:rd}, hence $x=0$ and $f=0$.
Set $g_k=V_0f_{h,k}$ with $V_0=\operatorname{diag}(h^{\nu_i})FE$ and
$\epsilon_k=y_k-Cz_{r,k}-C\hat e_k$.
The generalized MB-ESO (GMB-ESO)~\cite{chen2026mbeso}
for \eqref{eq:error} is
\begin{equation}
\begin{aligned}
 \hat e_{k+1}&=A_0\hat e_k+h(Bu_k+\Delta\phi_k)\\
 &\quad+E_0V_0^{-1}\hat g_k+L_e\epsilon_k,\\
 \hat g_{k+1}&=\hat g_k+L_g\epsilon_k .
\end{aligned}
\label{eq:observer}
\end{equation}
The gains $L_e,L_g$ in~\cite{chen2026mbeso} ensure that
only $g_{i,k+1}-g_{i,k}$ drives the error dynamics of
channel $i$. Thus the estimates are \emph{decoupled}.
Changing $g_j$ cannot affect $\hat g_i$ for $i\ne j$.
In a MIMO extension of the GESO~\cite{li2011generalized}, pole
placement alone cannot guarantee this separation. Identical
poles allow different transfers from $g_j$ to $\hat g_i$~\cite{chen2026mbeso}.

For arbitrary sequences, the nominal noise-free deadbeat
design~\cite{chen2026mbeso} recovers $g_i$ after $\nu_i+1$ steps.
Aligning the estimates before applying $V_0^{-1}$ gives
\begin{equation}
 \hat f_{h,k}=f_{h,k-\tau},\qquad
 \tau=1+\max_i\nu_i,\quad k>\tau .
 \label{eq:delay}
\end{equation}
At finite bandwidth, identical channel responses preserve
decoupling under $V_0^{-1}$.

\subsection{Dynamic Selective Disturbance Compensation}

The goal is to keep the controlled outputs on their reference
trajectories, \emph{i.e.}, $We_k=0$. A mismatched disturbance may
change an internal state even when the outputs track perfectly.
That state can affect the outputs later, after the disturbance
has disappeared. The controller must account for both effects.

\textbf{What must the controller cancel?}
Write $u_k=-K_xe_k+u_{d,k}$, where $-K_xe_k$ stabilizes
the nominal error dynamics and $u_{d,k}$ compensates for
$f_{h,k}=f_{a,k}-f_{r,k}$. Choose $K_x$ so that $I+hA_c$
is Schur, with $A_c=A-BK_x$. We first consider
\eqref{eq:error} with $\Delta\phi_k=0$,
\begin{equation}
 D_he_k=A_ce_k+Bu_{d,k}+Ef_{h,k}.
 \label{eq:trimerror}
\end{equation}
Suppose $We_k=0$. To keep $We_{k+1}=0$, we need
$WD_he_k=0$. Multiplying \eqref{eq:trimerror} by $W$
and solving for $u_{d,k}$ when $WB$ is nonsingular gives
\begin{equation}
 u_{d,k}=-JEf_{h,k}-JA_ce_k,\qquad J=(WB)^{-1}W .
 \label{eq:required}
\end{equation}
The first term cancels the effect of the current disturbance
on the next output. The second cancels the effect of the
state changes left by earlier disturbances.

\textbf{Why use a dynamic compensator?}
Applying \eqref{eq:required} to the full error $e_k$ would
also cancel the feedback $-K_xe_k$, since $JB=I$.
This would give $We_{k+1}=We_k$ even when $We_k\ne0$,
so the controller could not correct an initial tracking error.
We therefore use the second term only for the internal
motion that would occur under perfect tracking.

Substituting \eqref{eq:required} into \eqref{eq:trimerror}
gives $e_{k+1}=Z_he_k+hB_zf_{h,k}$, where
\begin{equation}
 Z_h=I+h(I-BJ)A_c,\qquad B_z=(I-BJ)E.
 \label{eq:subspace}
\end{equation}
Starting from $\eta_0=0$, this recursion predicts the internal
state deviation $\eta_k$ from past disturbance estimates.
The controller retains feedback on the estimated error $\hat e_k$
and uses $\eta_k$ in the second term of \eqref{eq:required},
\begin{equation}
\begin{aligned}
 \eta_{k+1}&=Z_h\eta_k+hB_z\hat f_{h,k},\\
 u_k&=-K_x\hat e_k-JE\hat f_{h,k}-JA_c\eta_k .
\end{aligned}
 \label{eq:control}
\end{equation}
If the disturbance supplies exactly what the reference motion
requires throughout the maneuver, $f_h$ is identically zero
and the ideal feedforward command vanishes.

\begin{theorem}
\label{thm:filter}
\textit{Selective compensation.}
Let $WB$ be nonsingular and
$\mathcal S=\operatorname{im}[B_z,Z_hB_z,\ldots,Z_h^{n-1}B_z]$.
With exact current estimates and $e_0=\eta_0=0$,
\eqref{eq:control} keeps $We_k=0$ for every sequence $f_h$
in \eqref{eq:trimerror}. This also holds for the nonlinear
system \eqref{eq:error} if $C\mathcal S=\{0\}$.
For fixed $K_x$, the unique proper feedforward transfer
$u_d=-K_d(z)f_h$ for \eqref{eq:trimerror} is
\begin{equation}
 K_d(z)=JE+hJA_c(zI-Z_h)^{-1}B_z .
 \label{eq:realization}
\end{equation}
If $Z_h$ is Schur on $\mathcal S$, a stable filter of order
at most $\dim\mathcal S$ suffices. A constant gain suffices
if and only if $JA_cv=0$ for all $v\in\mathcal S$.
\end{theorem}
\begin{proof}
Since $W(I-BJ)=0$, we have $\eta_k\in\mathcal S\subseteq
\ker W$. For \eqref{eq:trimerror} with exact estimates,
subtracting the update of $\eta_k$ from that of $e_k$ gives
\[
 e_{k+1}-\eta_{k+1}=(I+hA_c)(e_k-\eta_k).
\]
Thus feedback drives deviations from the predicted internal
motion to zero. For $e_0=\eta_0=0$, we have $e_k=\eta_k$
and hence $We_k=0$ at every step. For \eqref{eq:error},
if $e_k=\eta_k$ and $C\mathcal S=\{0\}$, then $Ce_k=0$
and $\Delta\phi_k=0$. The same conclusion follows by induction.

Equation~\eqref{eq:required} uniquely determines the motion
and hence \eqref{eq:realization}. Only the dynamics on
$\mathcal S$ are needed. The dynamic term vanishes exactly
when $JA_c\eta_k=0$ for every reachable filter state.
\end{proof}
Steady-state inversion~\cite{qin2021enhanced} requires a nonsingular
gain $G_u(1)=-WA_c^{-1}B$. Equation~\eqref{eq:required} uses
the effect of the input on the next output, so it requires
only $WB$ to be nonsingular for this inversion.

\section{Application to Fixed-Wing Aircraft}
\subsection{Aircraft Model and Sensor Configuration}

The case study uses the Osprey longitudinal model at
$25$~m/s~\cite{Kaiser2008,mackunis2008asymptotic,MacKunis2009}.
In \eqref{eq:physical}, $x_k=[V_k,\alpha_k,q_k,\theta_k]^T$
contains deviations in speed, angle of attack, pitch rate
and pitch angle. The inputs are elevator and thrust commands. The scalar $d_k$ is vertical wind speed.
With $h=0.005$~s and $t_k=kh$, the matrices are
\begin{equation}
\begin{aligned}
 A&=\begin{bmatrix}
 -.15&11.08&.08&-9.81\\
 -.03&-7.17&.83&0\\
 0&-37.35&-9.96&0\\
 0&0&1&0
 \end{bmatrix},\\
 B&=\begin{bmatrix}
 .003&.06\\10^{-5}&10^{-4}\\-.98&0\\0&0
 \end{bmatrix},\qquad
 B_d=\begin{bmatrix}-.444\\.288\\1.496\\0\end{bmatrix}.
\end{aligned}
\label{eq:air}
\end{equation}
\textbf{Sensor selection.}
The task is to track pitch rate and speed, $y_{c,k}=[q_k,V_k]^T$.
Measuring pitch angle makes the gravity correction
$9.81(\theta_k-\sin\theta_k)$ a known observer input.
To minimize sensor count, we test pitch angle alone and
then pair it with speed, angle of attack or pitch rate.

\textbf{Equivalent disturbance placement.}
Each disturbance enters one state equation. The tests cover all
four equations for one sensor and all six equation pairs
for each sensor pair. Table~\ref{tab:sensing}
applies Theorem~\ref{thm:sensor} to these 22 configurations.
Relative degrees follow the order of the measured outputs. Only two of the five reconstructable configurations preserve
both controlled outputs. Both measure speed and pitch angle.

\begin{table}[htbp]
\centering
\caption{Tests in Theorem~\ref{thm:sensor} for 22 sensor and disturbance configurations}
\label{tab:sensing}
\setlength{\tabcolsep}{1pt}
\renewcommand{\arraystretch}{1.12}
\begin{tabular*}{\columnwidth}{@{\extracolsep{\fill}}ccccc@{}}
\toprule
\shortstack{\textbf{Measured}\\\textbf{outputs}} &
\shortstack{\textbf{Equations}\\\textbf{driven by} $f_a$} &
\shortstack{\textbf{Relative}\\\textbf{degree vector}} &
\raisebox{.48ex}{\textbf{Reconstructability}} &
\shortstack{\textbf{Task}\\\textbf{equivalence}}\\
\midrule
\multicolumn{3}{c}{17 without full vector relative degree} & No & ---\\
\midrule
$\theta$ & $V$ & $(4)$ & Yes & No\\
$\alpha,\theta$ & $V,q$ & $(2,2)$ & Yes & No\\
$q,\theta$ & $V,\theta$ & $(3,1)$ & Yes & No\\
$V,\theta$ & $V,\alpha$ & $(1,3)$ & Yes & Yes\\
$V,\theta$ & $\alpha,q$ & $(2,2)$ & Yes & Yes\\
\bottomrule
\end{tabular*}
\end{table}

\begin{figure}[htbp]
 \centering
 \includegraphics[width=\columnwidth]{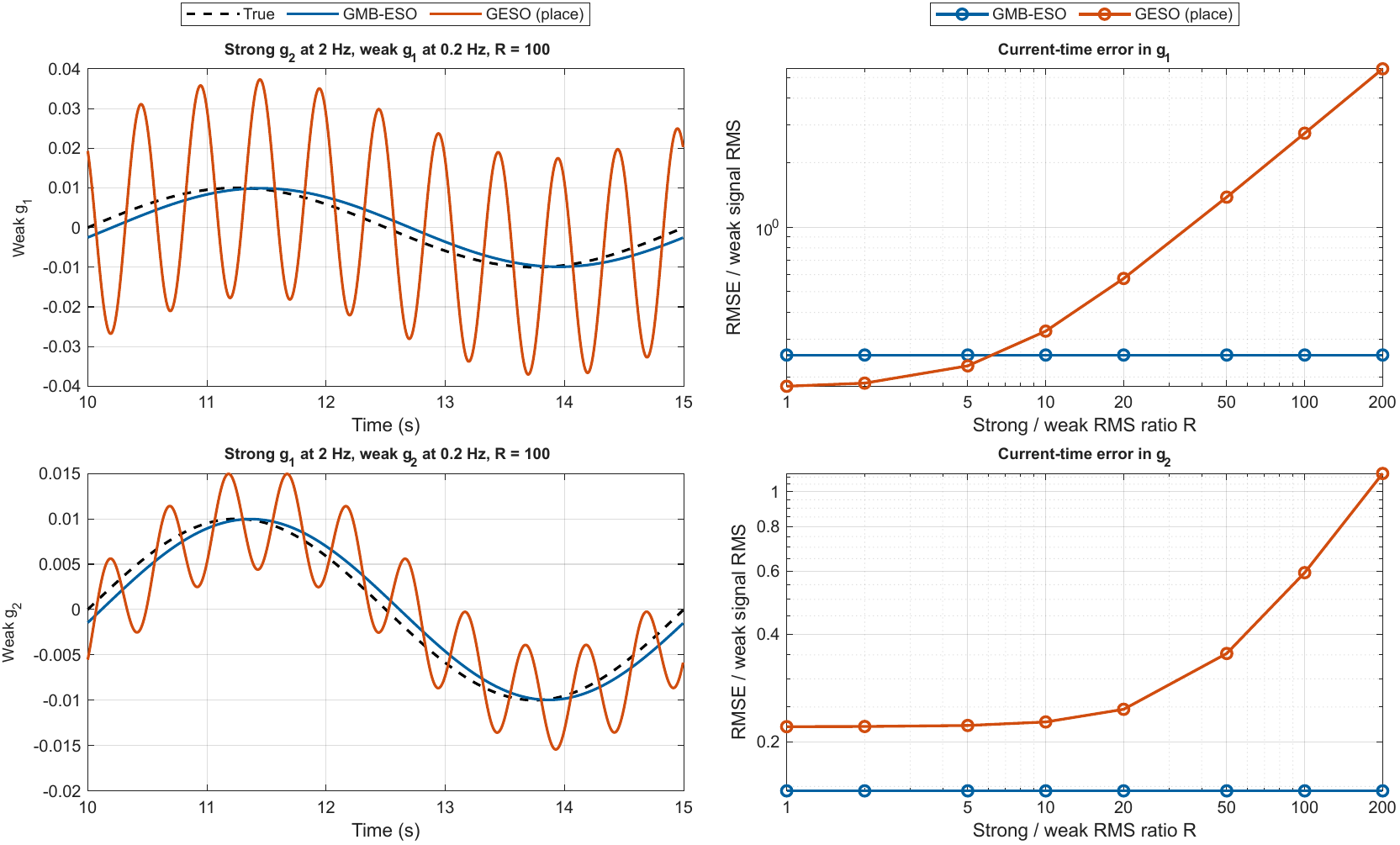}
 \caption{Comparison of disturbance decoupling performance
between the GMB-ESO and the GESO~\cite{li2011generalized}
with identical observer poles.}
 \label{fig:weak_channel}
\end{figure}

\textbf{Choice of relative degree.}
Under the deadbeat observer design, the relative degree
vector $(1,3)$ results in reconstruction delays of two
and four sampling periods for the two channels, respectively.
In contrast, $(2,2)$ gives the same delay of three sampling
periods for both channels. We therefore choose $(2,2)$,
which reduces the overall reconstruction delay from four
to three sampling periods according to \eqref{eq:delay}.
The corresponding disturbance distribution matrix is
$E=[E_\alpha,E_q]$, where $E_\alpha=[0,1,0,0]^T$ and
$E_q=[0,0,1,0]^T$.

\textbf{Equivalent system and equivalent disturbance.}
Under the same control input and consistent initial conditions,
the equivalent model from \eqref{eq:shift} reproduces both the
measured outputs $(V,\theta)$ and the controlled outputs
$(q,V)$ of the physical model, as required by
\eqref{eq:equivalence}. Its state is
\begin{equation}
 z_{a,k}=[V_k,\ \alpha_k-cd_k,\ q_k,\ \theta_k]^T,
 \label{eq:eqsystem}
\end{equation}
where $c=0.444/11.08$.

By \eqref{eq:match}, the two equivalent disturbances depend
on vertical wind speed through
\begin{equation}
 f_{a,k}=[a d_k-cD_hd_k,\ b d_k]^T,
 \label{eq:eqdisturbance}
\end{equation}
where $a=0.288-7.17c$ and $b=1.496-37.35c$.

Note that \eqref{eq:eqdisturbance} is used only for analysis.
The observer in \eqref{eq:observer} estimates $f_h=f_a-f_r$
directly from the measurements, the reference and the
control input. It requires no explicit knowledge of the
coefficients $a$, $b$, $c$, the wind speed $d_k$, or its
forward difference $D_hd_k$.

\subsection{Decoupling Performance of GMB-ESO and GESO}

Since the disturbance gain matrix $V_0=h^2CAE$ is
non-diagonal, we use the GMB-ESO~\cite{chen2026mbeso},
which applies the MB-ESO in the transformed disturbance
coordinates $g=V_0f_h$. The GMB-ESO guarantees decoupled
estimation of the components of $g$, whereas pole placement
alone in the GESO~\cite{li2011generalized} does not. The test
examines whether a strong disturbance in one channel affects
the estimate of a weak disturbance in the other.

\textbf{Disturbance design.}
A single vertical gust drives both equivalent disturbances
in \eqref{eq:eqdisturbance}, so their amplitudes cannot vary
independently. To vary the two components of $g$ independently,
we set $f_r=0$ and $f_a=V_0^{-1}g$ in the equivalent
system~\eqref{eq:equiv}, with
\begin{equation}
\begin{aligned}
 g_{i,k}&=\frac{10^{-4}}{R}\sin(2\pi\,0.2t_k),\\
 g_{j,k}&=10^{-4}\sin(2\pi\,2t_k).
\end{aligned}
\end{equation}
Here, $i\ne j$ and $R$ is the amplitude ratio of the
strong disturbance to the weak disturbance. The test varies $R$
with each channel in turn carrying the weaker signal.

\textbf{Results.}
Fig.~\ref{fig:weak_channel} compares the decoupling
performance of the GMB-ESO and GESO. The left panels
show the estimated weak disturbances at $R=100$,
while the right panels show how the relative RMSE
varies with $R$. The upper and lower panels correspond
to $g_1$ and $g_2$ being the weak disturbance,
respectively.

When $g_1$ is the weak disturbance, increasing $R$
from 1 to 100 increases the relative RMSE of the GESO
from $18.1\%$ to $274.5\%$, whereas that of the
GMB-ESO remains at $25.3\%$. When $g_2$ is the weak
disturbance, the relative RMSEs at $R=100$ are
$59.4\%$ and $14.6\%$ for the GESO and GMB-ESO,
respectively.

These results confirm that the estimation of a weak
disturbance by the GMB-ESO is unaffected by the
magnitude of the disturbance in the other channel.

\subsection{Tracking Performance and Wind Utilization}

The commands are $q_{r,k}=(\pi/90)\cos(0.55t_k)$~rad/s for pitch
rate and $V_{r,k}=0.4\sin(0.4t_k)$~m/s for speed deviation.
Integrating $D_h\theta_{r,k}=q_{r,k}$ from $\theta_{r,0}=0$
gives the reference pitch angle. The vertical wind in
\eqref{eq:physical} is
\[
 d_k=\min(1,t_k/2)\sin(0.55t_k+\varphi)~\mathrm{m/s}.
\]
The phase $\varphi$ ranges from $0^\circ$ to $330^\circ$ in
$30^\circ$ steps. No controller measures the wind.

All controllers use feedback poles $1-h\{2.5,3,3.5,4\}$
and observer poles $e^{-50h}$. To introduce model error,
we multiply the upper left $3\times3$ block of $A$ by $1.1$
and $B$ by $0.9$ in the plant only. All controllers and wind conditions, including
calm air, share 20 Gaussian noise realizations with standard
deviations of $0.01$~m/s for speed and $0.05^\circ$ for pitch angle.
Tracking RMSE and command RMS over $5$--$30$~s are averaged
across trials. The model imposes no actuator limits.

\textbf{Controller comparison.}
Total rejection (TR) replaces $\hat f_h$ in \eqref{eq:control}
with $\hat f_a$. The inversion baseline (INV)~\cite{mackunis2008asymptotic} also rejects
$\hat f_a$, uses the full reference state for feedback and
adds $JEf_r$. The two selective controllers compensate only
$\hat f_a-\hat f_r$. The static baseline adapts the gain
of Qin et al.~\cite[eq.~(23)]{qin2021enhanced}. Since the
steady-state gain for $(q,V)$ is singular, the calculation
uses $(V,\theta)$ and yields $K_d(1)$. The proposed controller
(HO) uses the dynamic compensator $K_d(z)$.

\begin{table}[t]
\centering
\caption{Mean performance over 12 wind phases and 20 noise realizations per phase.}
\label{tab:bench}
\setlength{\tabcolsep}{1.2pt}
\begin{tabular*}{\columnwidth}{@{\extracolsep{\fill}}lrrrr@{}}
\toprule
&\multicolumn{2}{c}{Tracking RMSE}&\multicolumn{2}{c}{Command RMS}\\
\cmidrule(lr){2-3}\cmidrule(l){4-5}
Controller & $q$ (deg/s) & $V$ (m/s) & Elevator & Thrust\\
\midrule
TR (ablation) & 7.457 & 0.6122 & 2.003 & 34.65\\
INV (inspired by~\cite{mackunis2008asymptotic}) & 2.477 & 0.6283 & 1.350 & 23.14\\
Static (adapted from~\cite{qin2021enhanced}) & 0.950 & 0.0659 & 1.290 & 18.81\\
\textbf{HO (ours)} & \textbf{0.431} & \textbf{0.0136} & \textbf{0.824} & \textbf{13.45}\\
\bottomrule
\end{tabular*}
\end{table}

Compared with static compensation (Table~\ref{tab:bench}),
HO reduces $q$ and $V$ RMSE by $54.7\%$ and $79.4\%$,
and elevator and thrust RMS by $36.1\%$ and $28.5\%$.

\begin{figure}[htbp]
\centering
\begin{tikzpicture}[x=2.12cm,y=.059cm,font=\footnotesize]
\draw[black!75,dashed,thick] (.18,55)--(.43,55);
\node[right] at (.43,55) {Nominal};
\draw[MidnightBlue,thick] (1.52,55)--(1.77,55);
\node[right] at (1.77,55) {Noise and model error};
\node[rotate=90] at (-.38,24) {Thrust RMS};
\foreach \x/\name in {0/HO,4.0916/TR}{
\begin{scope}[xshift=\x cm]
\foreach \y in {0,10,...,40}{
\draw[black!15] (0,\y)--(1.5,\y);
\node[left] at (0,\y) {$\y$};}
\draw[black!55] (0,47)--(0,0)--(1.5,0);
\draw[black!55,dotted] (1,0)--(1,47);
\foreach \t in {0,0.5,1,1.5} \node[below] at (\t,0){$\t$};
\node at (.28,45) {\textbf{\name}};
\end{scope}}
\draw[black!75,dashed,thick] plot coordinates {(0.00,7.3648) (0.10,6.6284) (0.20,5.8919) (0.30,5.1554) (0.40,4.4189) (0.50,3.6824) (0.60,2.9460) (0.70,2.2095) (0.80,1.4730) (0.90,0.7365) (1.00,0.0000) (1.10,0.7365) (1.20,1.4730) (1.30,2.2095) (1.40,2.9460) (1.50,3.6825)};
\draw[MidnightBlue,thick,mark=*,mark size=.8pt] plot coordinates {(0.00,13.4472) (0.10,12.9693) (0.20,12.5261) (0.30,12.1213) (0.40,11.7590) (0.50,11.4432) (0.60,11.1779) (0.70,10.9667) (0.80,10.8127) (0.90,10.7185) (1.00,10.6857) (1.10,10.7147) (1.20,10.8052) (1.30,10.9555) (1.40,11.1633) (1.50,11.4254)};
\draw[black!75,dashed,thick] plot coordinates {(1.93,29.7083) (2.03,30.3991) (2.13,31.0920) (2.23,31.7868) (2.33,32.4835) (2.43,33.1818) (2.53,33.8818) (2.63,34.5832) (2.73,35.2861) (2.83,35.9903) (2.93,36.6958) (3.03,37.4024) (3.13,38.1101) (3.23,38.8190) (3.33,39.5288) (3.43,40.2395)};
\draw[MidnightBlue,thick,mark=*,mark size=.8pt] plot coordinates {(1.93,34.6506) (2.03,35.3725) (2.13,36.0983) (2.23,36.8278) (2.33,37.5608) (2.43,38.2970) (2.53,39.0362) (2.63,39.7784) (2.73,40.5233) (2.83,41.2708) (2.93,42.0207) (3.03,42.7730) (3.13,43.5274) (3.23,44.2840) (3.33,45.0425) (3.43,45.8029)};
\node at (1.715,-11) {Disturbance level $\lambda$ ($f_a=\lambda f_r$)};
\end{tikzpicture}
\caption{At $\lambda=1$, the disturbance alone produces the commanded
motion in the nominal model. Solid curves average 20 trials.}
\label{fig:alignment}
\end{figure}
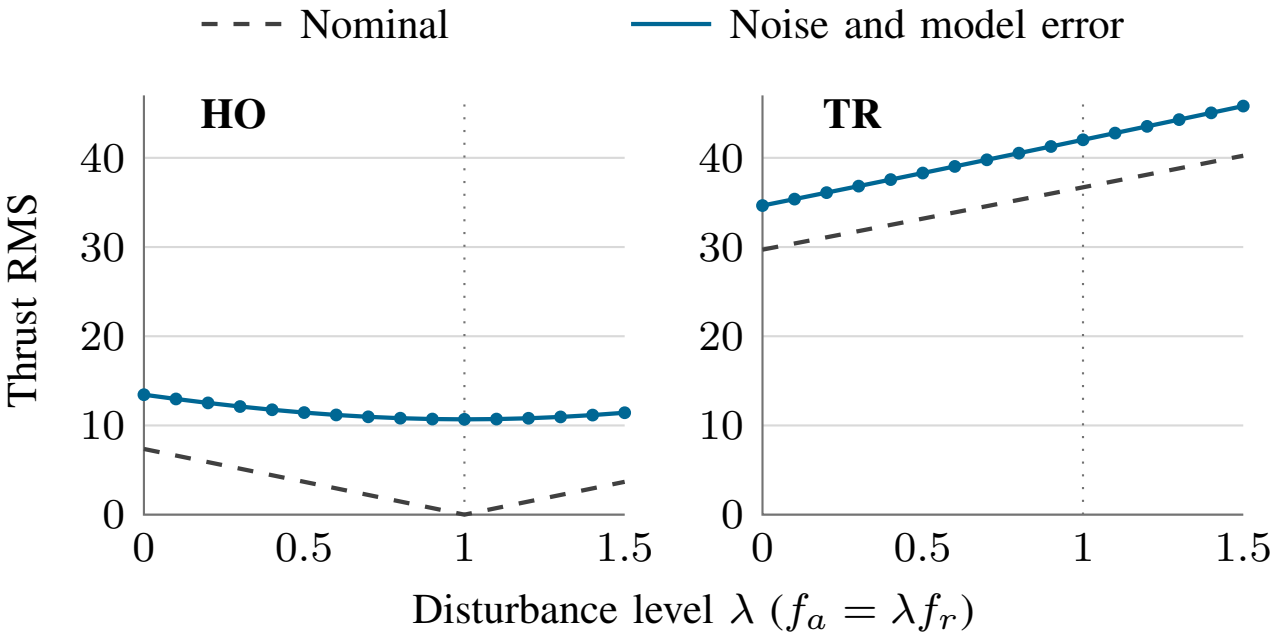

\begin{table}[!t]
\centering
\caption{Mean command RMS over 20 trials per wind condition.
Helpful ($0^\circ$) and harmful ($180^\circ$) refer to HO.}
\label{tab:gust_control}
\setlength{\tabcolsep}{1pt}
\begin{tabular*}{\columnwidth}{@{\extracolsep{\fill}}lrrrrrr@{}}
\toprule
&\multicolumn{3}{c}{Elevator}&\multicolumn{3}{c}{Thrust}\\
\cmidrule(lr){2-4}\cmidrule(l){5-7}
& Calm & Helpful & Harmful & Calm & Helpful & Harmful\\
\midrule
TR & 2.002 & 2.077 & 1.928 & 34.65 & 34.92 & 34.38\\
INV~\cite{mackunis2008asymptotic} & 1.348 & 1.282 & 1.417 & 23.14 & 22.84 & 23.44\\
Static~\cite{qin2021enhanced} & 1.288 & 1.263 & 1.317 & 18.81 & 18.76 & 18.87\\
\textbf{HO} & \textbf{0.820} & \textbf{0.775} & \textbf{0.872} & \textbf{13.45} & \textbf{13.36} & \textbf{13.55}\\
\bottomrule
\end{tabular*}
\end{table}

\textbf{Can the disturbance do all the work?}
If a disturbance alone keeps the aircraft on its reference,
should the controller cancel it? A single gust cannot produce
this maneuver, so this test sets $f_a=\lambda f_r$ in
\eqref{eq:equiv}. The disturbance supplies none, half or all of
the required forcing at $\lambda=0$, $0.5$ or $1$, respectively.

TR tries to cancel it all. HO makes up the shortfall or
cancels the excess. Starting on the reference, HO needs no
control at $\lambda=1$ in the noise-free nominal model
(Fig.~\ref{fig:alignment}). With noise and model error, raising
$\lambda$ from 0 to 1 cuts thrust RMS by $20.5\%$ for HO but
raises it by $21.3\%$ for TR. Both HO tracking errors fall.

\textbf{When does wind help?}
Relative to calm air, the $0^\circ$ wind cuts HO elevator RMS
by $5.47\%$ and the opposite wind raises it by $6.27\%$
(Table~\ref{tab:gust_control}). Pitch-rate RMSE changes by less
than $0.001$~deg/s.

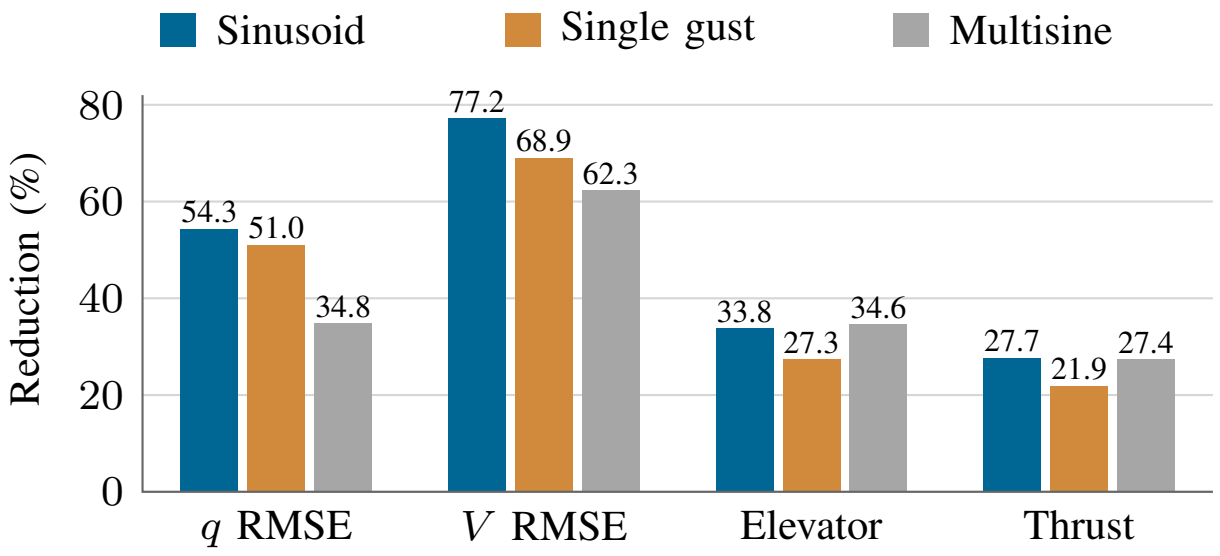
\begin{figure}[htbp]
\centering
\begin{tikzpicture}[x=.59cm,y=.032cm,font=\footnotesize]
\foreach \i in {0,20,40,60,80}{
 \draw[black!16] (0,\i)--(12,\i);
 \node[left] at (0,\i) {$\i$};}
\node[rotate=90] at (-1.28,44) {Reduction (\%)};
\foreach \i/\txt in {1.5/{$q$ RMSE},4.5/{$V$ RMSE},7.5/{Elevator},10.5/{Thrust}}
 \node[below] at (\i,0) {\txt};
\fill[MidnightBlue] (0.2,92) rectangle ++(.4,7);
\node[right] at (0.62,95.5) {Sinusoid};
\foreach \x/\v in {0.75/54.3,3.75/77.2,6.75/33.8,9.75/27.7}
 {\fill[MidnightBlue] ({\x-.32},0) rectangle ({\x+.32},\v);
  \node[above,inner sep=1pt,font=\fontsize{6}{7}\selectfont] at (\x,\v) {\v};}
\fill[BurntOrange!82!black] (4.06,92) rectangle ++(.4,7);
\node[right] at (4.48,95.5) {Single gust};
\foreach \x/\v in {1.50/51.0,4.50/68.9,7.50/27.3,10.50/21.9}
 {\fill[BurntOrange!82!black] ({\x-.32},0) rectangle ({\x+.32},\v);
  \node[above,inner sep=1pt,font=\fontsize{6}{7}\selectfont] at (\x,\v) {\v};}
\fill[black!35] (8.42,92) rectangle ++(.4,7);
\node[right] at (8.84,95.5) {Multisine};
\foreach \x/\v in {2.25/34.8,5.25/62.3,8.25/34.6,11.25/27.4}
 {\fill[black!35] ({\x-.32},0) rectangle ({\x+.32},\v);
  \node[above,inner sep=1pt,font=\fontsize{6}{7}\selectfont] at (\x,\v) {\v};}
\draw[black!60] (0,82)--(0,0)--(12,0);
\end{tikzpicture}
\caption{Minimum reduction with HO relative to the best baseline
for each metric across 12 sinusoidal winds, 20 single gusts
and 20 multisine winds.}
\label{fig:wind_range}
\end{figure}

\textbf{Other wind profiles.}
The 2-s raised-cosine gusts peak at $\pm1$~m/s and start at
$6,8,\ldots,24$~s. Each evaluation covers four seconds from
onset. Each multisine wind combines 20 sinusoids at
$0.05,0.10,\ldots,1$~Hz with independent random phases and
amplitude $1/\sqrt{40}$~m/s each after the same ramp.

For each wind and metric, HO has the lowest
20-trial mean (Fig.~\ref{fig:wind_range}). Yet all 20 multisine
winds raise both HO command RMS values above calm air.
\vspace{-3mm}
\section{Conclusion}

The proposed DI framework integrates
sensing, disturbance reconstruction, and selective compensation
for nonlinear MIMO systems. It accommodates matched and
mismatched disturbances without requiring disturbance convergence. The framework provides engineering guidance for achieving
both disturbance rejection and energy efficiency. The aircraft study demonstrates how favorable winds can reduce
control effort while maintaining tracking accuracy.
\vspace{-2mm}
\bibliographystyle{IEEEtran}
\bibliography{references}
\end{document}